\documentclass[aps,prb,10pt,twocolumn,superscriptaddress,amsmath,amssymb,floatfix,nofootinbib]{revtex4-2}

\usepackage{graphicx}
\usepackage{bm}
\usepackage[colorlinks=true,linkcolor=blue,citecolor=blue,urlcolor=blue]{hyperref}

\begin{document}

\title{Experimentally Determined Anisotropic and Temperature-Dependent Electron-Phonon Coupling in the Weyl Semimetal \texorpdfstring{WTe$_2$}{WTe2}}

\author{Jinghang Dai}
\thanks{These two authors contribute equally.}
\affiliation{Sibley School of Mechanical and Aerospace Engineering, Cornell University, Ithaca, New York 14853, USA}
\author{Han Huang}
\thanks{These two authors contribute equally.}
\affiliation{Sibley School of Mechanical and Aerospace Engineering, Cornell University, Ithaca, New York 14853, USA}
\author{Gustavo Alvarez}
\affiliation{Sibley School of Mechanical and Aerospace Engineering, Cornell University, Ithaca, New York 14853, USA}
\author{Joyce Christiansen-Salameh}
\affiliation{Sibley School of Mechanical and Aerospace Engineering, Cornell University, Ithaca, New York 14853, USA}
\author{Danrui Ni}
\affiliation{Department of Chemistry, Princeton University, Princeton, New Jersey 08544, USA}
\author{Ahmet Alatas}
\affiliation{Advanced Photon Source, Argonne National Laboratory, Argonne, Illinois 64039, USA}
\author{Mario Medina}
\affiliation{Sibley School of Mechanical and Aerospace Engineering, Cornell University, Ithaca, New York 14853, USA}
\author{Carla Slebodnick}
\affiliation{Department of Chemistry, Virginia Tech, Blacksburg, Virginia 24061, USA}
\author{Robert J. Cava}
\affiliation{Department of Chemistry, Princeton University, Princeton, New Jersey 08544, USA}
\author{Zhiting Tian}
\thanks{Corresponding author, \href{mailto:zhiting@cornell.edu}{zhiting@cornell.edu}}
\affiliation{Sibley School of Mechanical and Aerospace Engineering, Cornell University, Ithaca, New York 14853, USA}

\begin{abstract}
Electron-phonon coupling (EPC) gives rise to various interesting phenomena in two-dimensional (2D) transition-metal dichalcogenides (TMDs). While mode-resolved and temperature-dependent EPC matrix elements are crucial for understanding these exotic properties, experimental measurements remain limited due to inherent challenges. In this work, we report experimental measurements of phonon mode-resolved EPC in Weyl semimetal Td-WTe$_2$ by combining inelastic X-ray scattering on high-quality WTe$_2$ crystals at 17K and 297K with first-principles calculations to obtain mode-dependent EPC matrix elements. The EPC matrix elements show strong directional anisotropy and temperature dependence. We attribute this behavior to the temperature-induced Lifshitz transition around 160K, where the shift in chemical potential drastically changes the Fermi surface topology and, consequently, the Lindhard response function. Our thermal conductivity calculations, which only consider phonon-phonon scattering, significantly overestimate the experimental values below the Lifshitz transition temperature, providing additional evidence that strong EPC acts as an important phonon-scattering mechanism at low temperatures. Our findings reveal how the unique temperature-dependent and anisotropic EPC of WTe$_2$ strongly influences low-temperature phonon transport across the Lifshitz transition, establish mode-resolved EPC measurements as a sensitive probe of Fermi-surface topology, and can be harnessed for thermal management and phonon engineering in next-generation quantum and electronic applications.
\end{abstract}
\maketitle

\section{INTRODUCTION}

The interaction between electrons and phonons plays a fundamental role in determining numerous physical properties, including electrical conductivity, thermal conductivity, superconductivity, and topological phase transitions. In two-dimensional (2D) transition-metal dichalcogenides (TMDs), reduced dimensionality diminishes dielectric screening and enhances quantum confinement, resulting in potentially stronger electron-phonon coupling (EPC) that can give rise to exotic properties, including polarons \cite{ref1,ref2} exciton-polariton \cite{ref3}, CDW phase transition \cite{ref4,Huang2026CDW}, enhanced helicity preservation of optical excitations \cite{ref5}, and superconductivity \cite{ref6,ref7,ref8}. However, detailed knowledge of the mode-specific and temperature-dependent EPC in 2D TMDs remains largely unexplored. This knowledge gap hampers not only our fundamental understanding of this material family, but also the advancement of future technological innovations, including magnetic field sensors \cite{ref9}, pressure-tunable superconductors \cite{ref10}, optoelectronic devices \cite{ref11,ref12}, and quantum computers \cite{ref13,ref14}. Addressing these unknowns is, therefore, crucial to unlocking the full potential of 2D TMDs for next-generation technologies.

Because the intriguing properties of 2D TMDs observed at both high and low temperatures are strongly tied to phonons across the entire Brillouin zone, a comprehensive temperature-dependent and mode-dependent study of EPC spanning the entire Brillouin zone is imperative. Computationally, first-principles techniques have been applied to both metals \cite{ref15,ref16} and semiconductors \cite{ref17} in investigating EPC, where the coupling constants were extracted at 0K due to the inherent limitation of density functional theory (DFT). Fully understanding temperature-dependent phenomena, such as temperature-dependent Lifshitz transition \cite{ref18} and its effect on EPC, requires experimental measurements of phonon properties at different temperatures and throughout the Brillouin zone, which is a notoriously challenging task. Common methods for measuring EPC include (1) electron probes such as angle-resolved photoemission spectroscopy (ARPES) \cite{ref19,ref20}, which averages information over phonon momentum, and (2) phonon probes such as inelastic neutron scattering (INS) \cite{ref21} and inelastic X-ray scattering (IXS) \cite{ref22}, which directly access phonon peak energy and linewidth at specific phonon momentum points. More recently, resonant inelastic X-ray scattering (RIXS) has also emerged as a technique to measure momentum-resolved EPC \cite{ref23}, although its current energy resolution remains insufficient for the low-energy acoustic phonons. While INS provides direct phonon dispersion measurements, it is unsuitable for very small samples due to low cross sections. Other methods like optical pump-probe and scanning tunneling microscopy offer high spatial or temporal resolution yet lack comprehensive momentum-space information \cite{ref24}. Thus, IXS stands out as a powerful way to obtain the phonon-mode-resolved scattering rates of tiny single crystals \cite{ref25,ref26,ref27,ref28}. Note that the IXS-measured phonon linewidths contain different scattering mechanisms. The contribution from phonon-phonon anharmonic scattering to the total phonon scattering rate must be excluded, especially at high temperatures, to obtain temperature-dependent and phonon mode-resolved EPC matrix elements.

Tungsten telluride (WTe$_2$) is an exemplary 2D TMD and was recently confirmed as a type II Weyl semimetal where the Weyl points exist at the boundary between electron and hole pockets. As a layered TMD crystallizing in a distorted version of the common MoS$_2$ structure type, Td-WTe$_2$ (space group $Pnm2_1$) has been experimentally verified to be the most thermodynamically stable phase \cite{ref29}. Td-WTe$_2$ does not exhibit intrinsic superconductivity down to 0.3 K at ambient pressure. However, when subjected to high pressure, it transitions into a superconducting phase (1T') with a transition temperature of around 6\textasciitilde{}7 K \cite{ref30,ref31}. Td-WTe$_2$ also exhibits novel behaviors, including giant magnetoresistance \cite{ref9}, anomalous Hall effect \cite{ref32}, phonon-mediated hydrodynamic electron flow \cite{ref33,ref34}, and layer-dependent electronic and thermal properties \cite{ref35,ref36}. Correspondingly, Td-WTe$_2$ is attractive for applications in environments with extreme temperatures and pressures, such as highly sensitive low-temperature magnetic-field sensors or high-field temperature sensors in cryogenics \cite{ref9,ref37,ref38,ref39}, pressure-induced superconductivity at low temperature \cite{ref6,ref10}, and optical applications due to its pressure-dependent optical conductivity \cite{ref40}, as well as applications in semiconductors, batteries, catalysts, etc. Gaining an experimental understanding of EPC in WTe$_2$ presents an intriguing opportunity to fulfill the remarkable potential of this material. However, a comprehensive study that simultaneously leverages insights from both electronic and phonon structures has yet to be conducted on WTe$_2$.

In this work, we investigated the mode- and temperature-dependent EPC in WTe$_2$ using high-resolution IXS, combined with first-principles calculations for electronic structures and anharmonic phonon scattering contributions. Notably, the electronic band structure calculations were performed using the full-potential linearized augmented plane-wave plus local orbitals [FP-(L)APW+LO] method, including spin-orbit coupling \cite{ref26}, which accurately captures the band structure near the Fermi level. While the IXS-measured phonon energies agree well with our first-principles phonon calculations, the measured phonon linewidths show significant deviations from calculated phonon-phonon linewidths at low temperature. At 297K, phonon anharmonic scattering dominates the total scattering rate, whereas at 17K, where phonon anharmonic scattering diminishes, the EPC contribution becomes significant. Therefore, to accurately extract EPC at 297K, we must subtract the anharmonic scattering contribution from the total linewidth measured by IXS, a step that, to our knowledge, has not been taken in previous studies. Our extracted EPC matrix elements unveil striking anisotropy and temperature dependence. This anisotropy manifests in the direction-dependent temperature response of the coupling: along the X-S path, the coupling is stronger at 17 K than at 297 K, while along the S-Y path it is enhanced at 297 K. Along X-$\Gamma$-Y, the coupling strengths remain comparatively consistent between the two temperatures, with the exception of the first longitudinal mode (LM1) along $\Gamma$-X. This directional and temperature dependence is attributed to the Lifshitz transition at 160K, where the temperature-induced shift in chemical potential dramatically alters the Fermi surface topology and, consequently, the Lindhard response function. Overall, the EPC strength remains comparable between 17K and 297K when considering all directions. Moreover, since the phonon anharmonic scattering becomes much stronger at 297K compared to 17K, EPC becomes relatively less significant on thermal transport at high temperatures. This is evidenced by our thermal conductivity calculations -{}- while DFT calculations considering only phonon-phonon scattering reproduce experimental data well at room temperature, they significantly overestimate thermal conductivity at low temperatures where phonon-phonon scattering becomes weak, and EPC emerges as an increasingly important scattering mechanism.

We significantly advanced the framework to determine the temperature- and mode-dependent EPC matrix elements and this can be widely applied to other materials. Our findings reveal the microscopic mechanisms behind the unique EPC behavior of WTe$_2$ and establish mode-resolved EPC measurements as a sensitive probe of its Fermi-surface topology. Additionally, directional anisotropy can be harnessed to optimize thermal management in next-generation electronic devices.

\section{METHODS}

\begin{figure*}[t]
    \centering
  \includegraphics[width=0.98\textwidth]{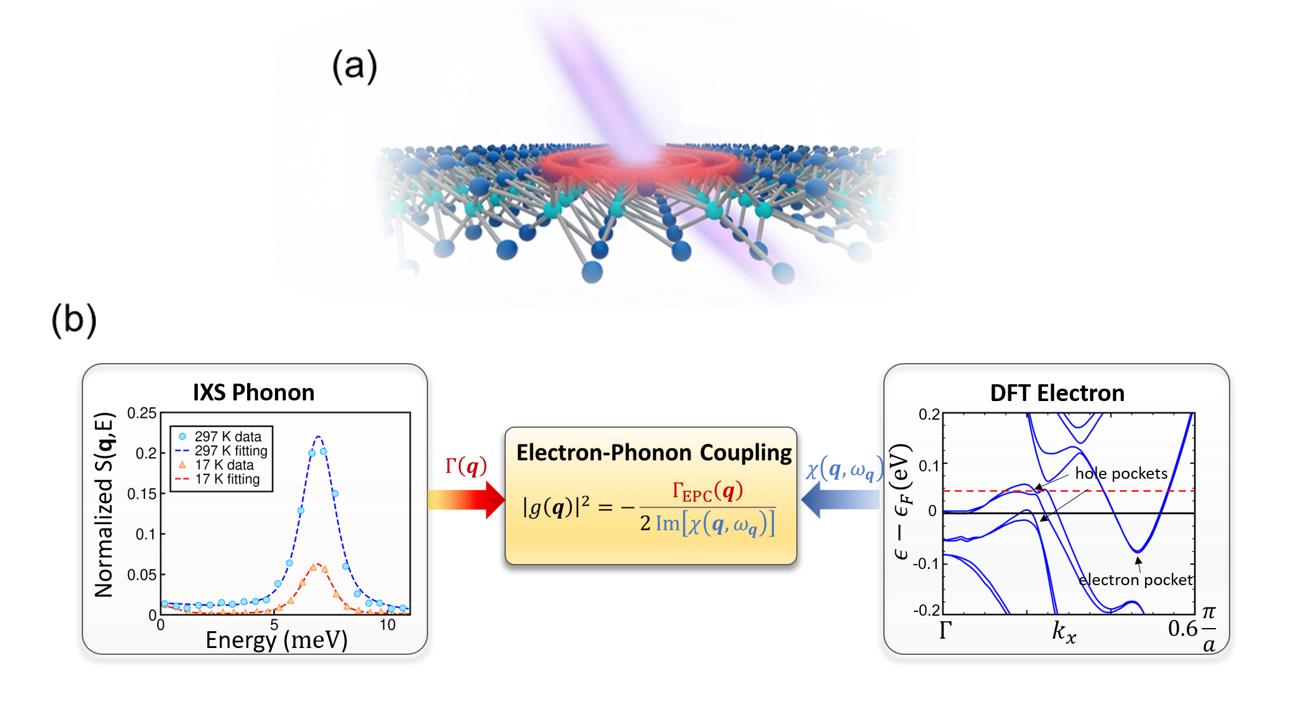}
    \caption{(a) The illustration of the IXS experiment performed on WTe$_2$ in a transmission geometry. (b) Flow chart of obtaining EPC matrix elements for WTe$_2$. In the DFT band structure (right panel), the horizontal red dashed line represents $\mu(297\ \mathrm{K}) = 45$ meV. During the Lifshitz transition, the Fermi surface topology undergoes fundamental changes due to the suppression of the hole pockets.}
    \label{fig:1}
\end{figure*}

The crystals of WTe$_2$ were synthesized by the vapor transport method \cite{ref9}. The high crystal quality was confirmed by single-crystal X-ray diffraction. We carried out the IXS measurement in the transmission geometry (Fig.~\ref{fig:1} (a)) at Advanced Photon Source, Argonne National Laboratory. We fitted the IXS data with the damped harmonic oscillation (DHO) model to extract the phonon frequency and linewidth \cite{ref41,ref42,ref43,ref44}. First-principles calculations provide electronic band structure, phonon dispersion, lifetimes, and lattice thermal conductivity \cite{ref45,ref46,ref47}. The details of the crystal growth and characterization, IXS experiment, and first-principles calculations are included in the Supplementary Information (SI).

Experimentally extracting the EPC matrix element across the Lifshitz transition (160K) requires IXS-measured phonon linewidth and the electronic susceptibility at 297 K and 17 K (Fig.~\ref{fig:1}(b)). The EPC constant $g$ is defined through the electron-phonon interaction Hamiltonian
\begin{equation}
 \begin{aligned}
 H_{e-ph}={}&\sum_{mn\mathbf{k}\mathbf{q}\nu}g_{mn\nu}(\mathbf{k},\mathbf{q})\\
 &\quad c^{\dagger}_{m,\mathbf{k}+\mathbf{q}}c_{n,\mathbf{k}}\bigl(b_{\mathbf{q}\nu}+b^{\dagger}_{-\mathbf{q}\nu}\bigr)
 \end{aligned}
 \label{eq:hamiltonian}
\end{equation}
where $c^{\dagger}_{m,k}$, $c_{m,k}$ are creation and annihilation operators of an electron with momentum $k$ and band index $m$ ($n$), while $b^{\dagger}_{q\nu}$, $b_{q\nu}$, are creation and annihilation operators of a phonon with momentum $q$ and branch number $\nu$. The Fermi surface average is given by
\begin{widetext}
\begin{equation}
 |g_{\nu}(\mathbf{q})|^2\equiv\frac{A\sum_{mn,\mathbf{k}}|g_{mn\nu}(\mathbf{k},\mathbf{q})|^2[f(\epsilon_{n\mathbf{k}})-f(\epsilon_{m,\mathbf{k}+\mathbf{q}})]\delta(\hbar\omega_{\mathbf{q}\nu}+\epsilon_{n\mathbf{k}}-\epsilon_{m,\mathbf{k}+\mathbf{q}})}{\sum_{mn,\mathbf{k}}[f(\epsilon_{n\mathbf{k}})-f(\epsilon_{m,\mathbf{k}+\mathbf{q}})]\delta(\hbar\omega_{\mathbf{q}\nu}+\epsilon_{n\mathbf{k}}-\epsilon_{m,\mathbf{k}+\mathbf{q}})}
 \label{eq:fermi-average}
\end{equation}
\end{widetext}
where $\omega_{\boldsymbol{q}\nu}$ and $\varepsilon_{n\boldsymbol{k}}$ are the phonon and electron band structures, respectively, $f(\epsilon)$ is the Fermi-Dirac distribution function, and $A$ is the unit-cell area. The contributing states are not confined to the Fermi surface itself but to a narrow energy interval set by the Fermi-Dirac weighting above. The sum runs over electronic quantum numbers ($k$, $m$, $n$) only, so $|g_{\nu}(\boldsymbol{q})|^2$ retains full resolution in phonon wavevector $\mathbf{q}$ and branch $\nu$. This Fermi-surface-averaged matrix element is the primary quantity we extract experimentally. Within the Random Phase Approximation, the matrix element $|g(\boldsymbol{q})|^2$ (phonon branch label $\nu$ dropped for simplicity) that couples two electrons with wave vectors $\boldsymbol{k}$ and $\boldsymbol{k}'$ with a phonon with wave vector $\boldsymbol{q}=\boldsymbol{k}-\boldsymbol{k}'$ is given by
\begin{equation}
 |g(\boldsymbol{q})|^2=-\frac{\Gamma_{\mathrm{EPC}}(\boldsymbol{q})}{2\mathrm{Im}[\chi(\boldsymbol{q},\omega_{\boldsymbol{q}})]}
 \label{eq:epc}
\end{equation}
where $\Gamma_{\mathrm{EPC}}(\boldsymbol{q})$ is the contribution from EPC to the phonon linewidth. To isolate the $\Gamma_{\mathrm{EPC}}(\boldsymbol{q})$, we subtract phonon anharmonic scattering linewidth ($\Gamma_{\mathrm{ph}}(\boldsymbol{q})$) from the total linewidth measured by IXS, such that $\Gamma_{\mathrm{EPC}}(\boldsymbol{q})=\Gamma(\boldsymbol{q})-\Gamma_{\mathrm{ph}}(\boldsymbol{q})$. At 297 K, $\Gamma_{\mathrm{ph}}(\boldsymbol{q})$ becomes significant, making this subtraction crucial to accurately extract EPC linewidths. In contrast, at 17 K, $\Gamma_{\mathrm{ph}}(\boldsymbol{q})$ is comparatively negligible, and EPC dominates the total measured linewidth ($\Gamma_{\mathrm{EPC}}(\boldsymbol{q})\cong\Gamma(\boldsymbol{q})$). $\mathrm{Im}[\chi(\boldsymbol{q},\omega_{\boldsymbol{q}})]$ is the imaginary part of the Lindhard response function, which is given by
\begin{widetext}
\begin{equation}
 \mathrm{Im}[\chi(\boldsymbol{q},\omega_{\boldsymbol{q}})]=\sum_{m,n}\int_{\mathrm{BZ}}\frac{d\boldsymbol{k}}{2\pi}[f(\epsilon^{m}_{\boldsymbol{k}+\boldsymbol{q}})-f(\epsilon^{n}_{\boldsymbol{k}})]\delta(\hbar\omega_{\boldsymbol{q}}+\epsilon^{n}_{\boldsymbol{k}}-\epsilon^{m}_{\boldsymbol{k}+\boldsymbol{q}})
 \label{eq:lindhard}
\end{equation}
\end{widetext}
where $\omega_{\boldsymbol{q}}$ the phonon frequency at wave vector $\boldsymbol{q}$, and $\epsilon^{n}_{\boldsymbol{k}}$ the electron band structure of band $n$. The imaginary part of the Lindhard function characterizes the response of the electrons to external perturbations, such as phonons. For WTe$_2$, accurately capturing the electron and hole pocket structures near the Fermi level is crucial to correctly model the Lifshitz transition, during which the Fermi surface topology changes at 160 K, when two of the four-hole pockets become buried below the chemical potential. Therefore, both occupied and unoccupied bands are critical to electron-phonon scattering processes across the Fermi level. Since ARPES can only access occupied bands, we used DFT calculations with the WIEN2K code \cite{ref48}, employing FP-LAPW+LO method (detail included in SI), to obtain the electronic band structure containing both occupied and unoccupied band information. Our calculated electronic band structure demonstrates excellent agreement with the literature calculation and high-resolution ARPES measurements for occupied bands \cite{ref18}. To calculate the temperature dependence of the Lindhard function, we need to properly account for the temperature-induced chemical potential shift $\mu(T)$. In semimetallic WTe$_2$, unlike conventional metals where $\mu$ changes negligibly for thermal energies well below the Fermi energy ($k_B T\ll E_F$), the chemical potential can shift significantly with temperature due to the small energy separation between electron and hole bands near $E_F$. During the Lifshitz transition, the shift in chemical potential dramatically alters the Fermi surface topology by changing the occupation of electronic states near the Fermi level. Thus, the Fermi-Dirac distribution function appearing in Eq.~(\ref{eq:lindhard}) needs to be properly modified based on this shift. According to Ref.~\cite{ref18}, we set $\mu(297K)=45\mathrm{meV}$ and $\mu(17K)\cong0\mathrm{meV}$. The temperature dependence of $\chi(\boldsymbol{q},\omega_{\boldsymbol{q}})$ thus arises from both the explicit temperature dependence of the Fermi-Dirac distribution and the implicit temperature dependence through $\mu(T)$. We also found that including inter-band transitions in the Lindhard function calculations is crucial for accurately determining the EPC matrix elements, primarily due to the multi-band processes near the Fermi level that occur during the Lifshitz transition.

\section{RESULTS AND DISCUSSION}

\begin{figure*}[t]
  \centering
  \includegraphics[width=\textwidth]{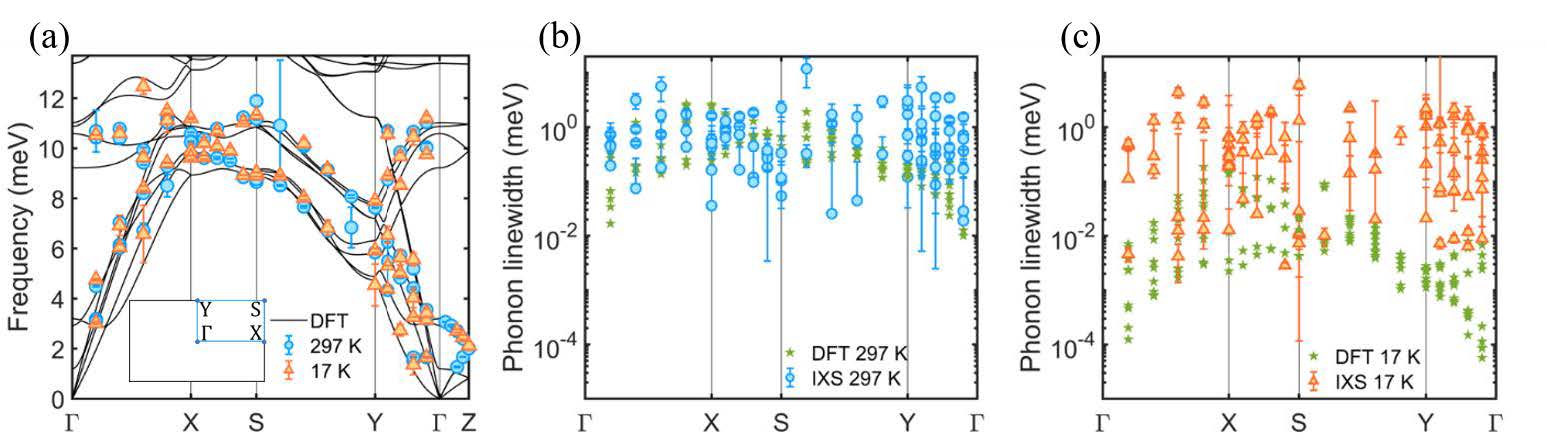}
  \caption{(a) DFT phonon dispersion (black solid lines) and the IXS phonon energies (symbols, with error bars) of WTe$_2$ at 297 K (blue circles) and 17 K (orange triangles), with inset showing two-dimensional Brillouin zone of Td-WTe$_2$ with the high-symmetry points $\Gamma$, X, S, and Y labeled, and high-symmetry lines highlighted in blue. (b) DFT-calculated phonon linewidth from phonon-phonon scattering (green stars) and the IXS linewidth data (blue circles) with error bars at 297 K. (c) DFT phonon linewidth (green stars) and the IXS linewidth data (orange triangles) with error bars at 17 K. Error bars represent one standard deviation (1$\sigma$) of the fitted parameters obtained from the covariance matrix of the fits (SI); only data points with reliable fits are shown.}
  \label{fig:2}
\end{figure*}

The comparison between the measured and calculated phonon dispersion is depicted in Fig.~\ref{fig:2}(a). The IXS data at both 297 K and 17 K match the calculated phonon dispersion well, as shown in Fig.~\ref{fig:2}(a). Since the measured dispersion at both temperatures match well with each other and the thermal expansion of WTe$_2$ between these two temperatures is only 0.23\% \cite{ref6,ref49}, we conclude that there is no observable phonon softening or hardening upon cooling beyond the experimental uncertainty (details shown in Fig. S52 in SI). The most notable result comes from the phonon linewidth. While the IXS phonon linewidth is comparable to the DFT-calculated phonon linewidth from phonon-phonon scattering at 297 K (Fig.~\ref{fig:2}(b)), the linewidth difference between IXS and DFT is about 3 orders of magnitude at 17 K (Fig.~\ref{fig:2}(c)). This means that at 297K, phonon anharmonic scattering dominates the total scattering rate, whereas at 17K, EPC contribution dominates. Therefore, we must subtract the anharmonic contribution from the total phonon linewidth measured by IXS, especially at high temperatures.

\begin{figure}[t]
  \centering
  \includegraphics[width=0.85\columnwidth]{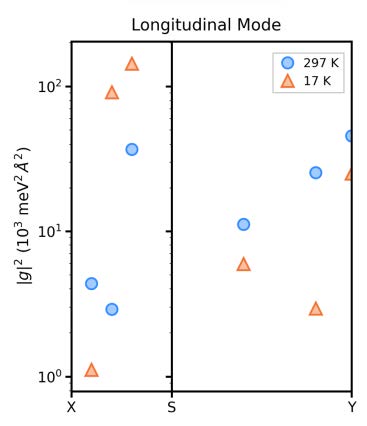}
  \caption{Mode-resolved EPC matrix elements of LM along the X-S-Y directions at 297 K and 17 K. The relative magnitude at the two temperatures reverses between the two segments: the coupling is enhanced at 17 K along X-S, whereas it is stronger at 297 K along S-Y.}
  \label{fig:3}
\end{figure}

\begin{figure*}[t]
  \centering
  \includegraphics[width=\textwidth,height=0.72\textheight,keepaspectratio]{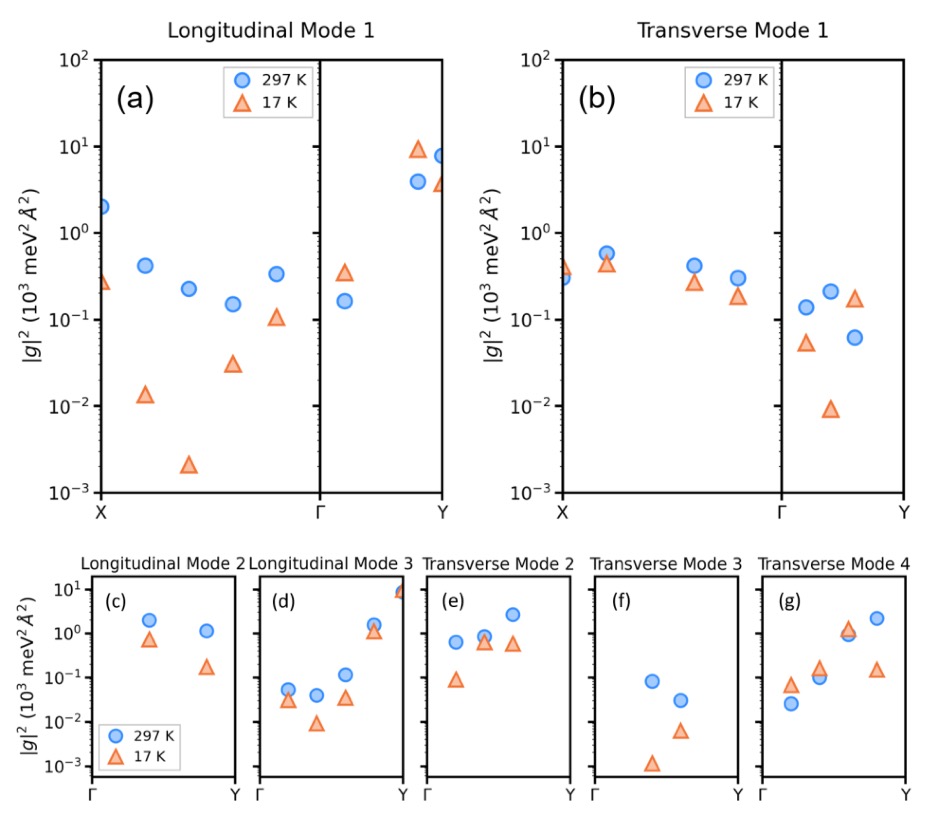}
  \caption{Mode-resolved EPC matrix elements along the X-$\Gamma$-Y path at 297 K and 17 K. (a), (b) The first longitudinal mode (LM1) and the first transverse mode (TM1) along the X-$\Gamma$-Y directions. (c)-(g) The remaining measured modes along the $\Gamma$-Y direction, along which the temperature-induced changes are comparatively smaller.}
  \label{fig:4}
\end{figure*}

Using the phonon linewidths from our IXS measurements, phonon-phonon calculations, and electronic structure calculations, we were able to determine the mode-dependent (or \textbf{q}-dependent) EPC matrix elements, $|g(\boldsymbol{q})|^2$, as plotted in Fig.~\ref{fig:3} and Fig.~\ref{fig:4} (an overview of all measured data points is provided in Fig. S51 of the SI). A notable feature of our results is the strong anisotropy: the zone-center X-$\Gamma$-Y and zone-boundary X-S-Y directions differ in how they respond to temperature. Along the zone boundary, the X-S path displays enhanced EPC at 17 K while the S-Y path shows the opposite, with stronger coupling at 297 K. Along X-$\Gamma$-Y, the temperature-induced changes are comparatively small, with the exception of LM1 along $\Gamma$-X.

While the directional anisotropy of the EPC is present at both temperatures, its temperature dependence can be traced to the previously reported temperature-induced Lifshitz transition at 160 K, which lies between our two measurement temperatures. Across this transition, the chemical potential shift alters the Fermi surface topology: two of the four hole pockets (in the full Brillouin zone, Fig.~\ref{fig:1}(b)) present at the Fermi surface at 17 K are completely buried below the shifted chemical potential at 297 K, resulting in a drastically reduced density of states near Fermi surface and overall electronic response, which directly alters the EPC matrix elements.

To substantiate these trends at the level of individual branches, we compare the mode-resolved EPC matrix elements at the two temperatures in Fig.~\ref{fig:3} and Fig.~\ref{fig:4}. Along zone boundary directions X-S-Y, we only measured one longitudinal mode (LM) and the relative magnitudes at 17 K and 297 K reverse between the X-S and S-Y segments (Fig.~\ref{fig:3}): the coupling is enhanced at 17 K along X-S, whereas it is stronger at 297 K along S-Y. In contrast, along the $\Gamma$-Y directions, we have multiple distinguishable LMs and transverse modes (TMs), and the temperature-induced changes of the EPC matrix elements are comparatively smaller for all measured branches (Fig.~\ref{fig:4} (a-g)), indicating that the coupling strengths are relatively temperature-insensitive along $\Gamma$-Y for all modes. Along the $\Gamma$-X direction, LM1 has 2-3 orders of magnitude temperature dependence (Fig.~\ref{fig:4}(a)), while for all the transverse modes the dependences are relatively small (Fig.~\ref{fig:4} (c-g)).

\begin{figure*}[t]
  \centering
  \includegraphics[width=0.98\textwidth]{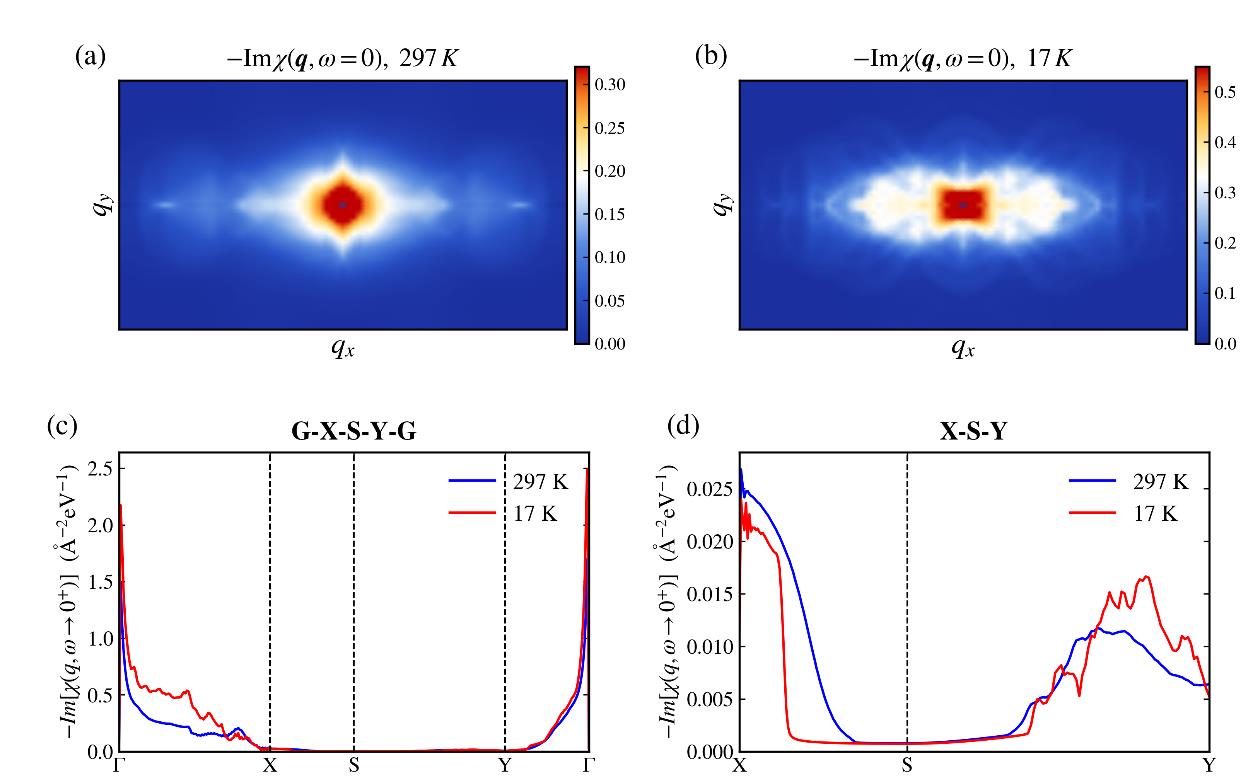}
  \caption{(a-b) 2D density plot of the imaginary part of Lindhard response function at 297 K and 17 K; (c-d) imaginary part of Lindhard response functions along high symmetry directions, where (d) highlights the differences between the two temperatures along zone boundaries where the shift in EPC matrix elements is large. We can see the temperature dependence results in a complex, non-monotonic shift of the electronic response.}
  \label{fig:5}
\end{figure*}

Both the anisotropy and the temperature dependence in EPC matrix elements can be traced to the electronic response. The calculated imaginary part of the Lindhard response function at 297 K and 17 K is shown in Fig.~\ref{fig:5}. It is strongly anisotropic at both temperatures and evolves nonuniformly with momentum across the Lifshitz transition (Fig.~\ref{fig:5}(a-b)). The change between 297 and 17 K is not confined to one direction: Fig.~\ref{fig:5}(c) shows strong temperature dependence along $\Gamma$-X, while Fig.~\ref{fig:5}(d) zooms in on the much weaker response along X-S-Y, which also varies between the two temperatures. The current dataset suggests the following picture. Because the electron and hole pockets are located along $\Gamma$--X, the electronic response is strongly momentum dependent. Phonons propagating along X--$\Gamma$--Y sample a comparatively large phase space for low-energy electronic excitations, whereas zone-boundary wavevectors along X--S--Y are less well matched to the available intra- and inter-pocket transitions. Since the phonon linewidth reflects the product of the squared EPC matrix element and the electronic response, the comparable linewidths observed along X--S--Y and X--$\Gamma$--Y, despite the more limited electronic phase space along X--S--Y, require substantially larger EPC matrix elements near the zone boundary. The evolution of the Fermi surface across the Lifshitz transition further redistributes this phase space in a strongly momentum-selective manner. Importantly, X--S and S--Y exhibit opposite temperature dependences, indicating that the disappearance of the hole pockets does not simply suppress the electronic response uniformly along the zone boundary. Instead, different wavevectors along X--S and S--Y connect distinct regions of the electronic structure, such that the loss of the hole pockets and accompanying shift of the chemical potential can reduce the available scattering phase space for some wavevectors while enhancing or preserving it for others. This momentum-selective redistribution provides a natural explanation for why the temperature dependence is particularly pronounced near the zone boundary and why its sign differs between X--S and S--Y. More broadly, these results show that the anisotropy and temperature evolution of the measured phonon linewidths reflect the interplay between strongly momentum-dependent EPC matrix elements and the evolving electronic scattering phase space across the Lifshitz transition.

Our findings establish that the measured EPC anisotropy is not just a passive consequence of the orthorhombic lattice but a dynamical fingerprint of the Weyl-pocket Fermi surface and its momentum-dependent screening, elevating mode-resolved EPC to a direct probe of the Lifshitz transition that complements conventional electronic spectroscopies. More importantly, it reveals that topological protection in Td-WTe$_2$ is itself anisotropic: the Weyl carriers remain robust along some directions but are markedly more vulnerable to phonon-mediated decoherence along others, pinpointing the channels through which thermal lattice fluctuations most readily destabilize the topological state. Mapping these direction-dependent vulnerabilities provides concrete guidance for designing topological devices and engineering material properties.

\begin{figure}[tbp]
  \centering
  \includegraphics[width=\columnwidth]{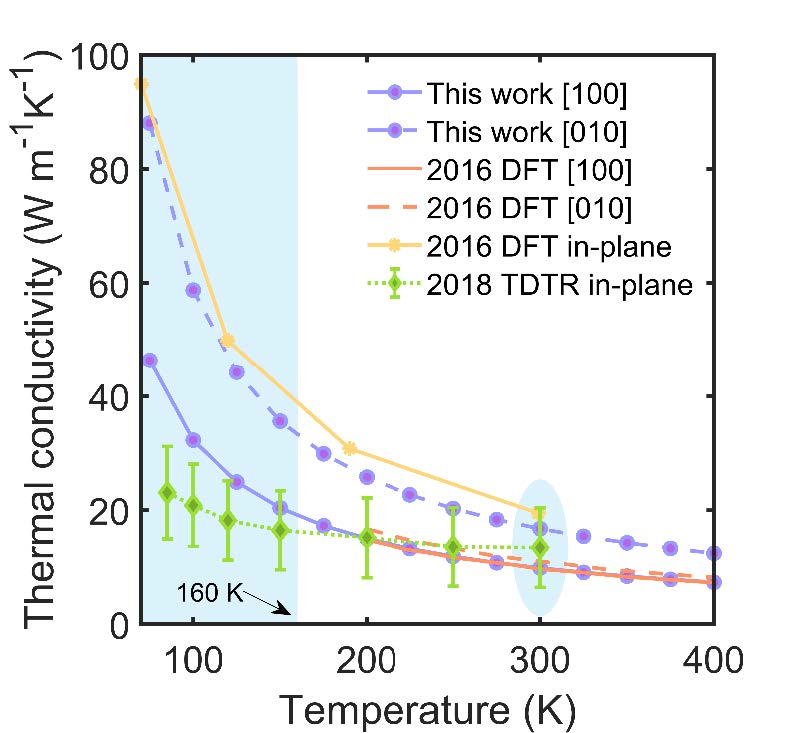}
  \caption{Comparison between calculated lattice thermal conductivity in this work (purple curves) and other works (orange and yellow curves) \cite{ref53,ref54}, and measured thermal conductivity from TDTR (green curves) \cite{ref52}.}
  \label{fig:6}
\end{figure}

To further illustrate how unusually large EPC matrix elements affect transport properties, we calculated the lattice thermal conductivity of WTe$_2$ in both [100] direction and [010] direction by solving the phonon Boltzmann transport equation using ShengBTE \cite{ref50} (Fig.~\ref{fig:6}). Since the electronic contribution to thermal conductivity is more than 5 times smaller than the lattice contribution at 300K \cite{ref51}, we can meaningfully compare our calculated lattice thermal conductivity with the total measured thermal conductivity. At 297 K, our DFT-calculated lattice thermal conductivity agrees well with experimental measurements \cite{ref52} and previous calculations \cite{ref49,ref50}, as seen in the shaded ellipse in Fig.~\ref{fig:6}. This agreement occurs because at high temperatures, phonon-phonon scattering rates are large and dominate, making EPC effects less prominent in dictating the thermal transport properties. However, as temperature decreases below the Lifshitz transition temperature (\textasciitilde{}160K), the measured thermal conductivity becomes significantly lower than our DFT predictions, as highlighted by the shaded rectangle in Fig.~\ref{fig:6}. This growing discrepancy at low temperatures arises because phonon-phonon scattering rates decrease substantially with temperature, while EPC remains strong in WTe$_2$ even at low temperatures, as evidenced by our IXS measurements. Since DFT calculations only account for phonon-phonon scattering, they significantly overestimate the thermal conductivity at low temperatures where EPC becomes the dominant scattering mechanism. This observation provides independent validation of our IXS-measured linewidths and demonstrates the crucial role of EPC in determining the thermal transport properties of WTe$_2$, particularly at low temperatures where conventional phonon-phonon scattering becomes weak.

Beyond quantum applications, our results have important implications for thermal management in WTe$_2$-based devices. The strong and anisotropic EPC we observed explains the anomalous thermal transport behavior, particularly at low temperatures where the EPC dominates over conventional phonon-phonon scattering. This insight is crucial for designing next-generation electronic devices that operate in low-temperature regimes. Understanding how EPC varies with direction and temperature allows for more precise control over thermal transport, potentially enabling optimized heat dissipation in electronic devices. Our work thus provides a comprehensive foundation for both fundamental research in topological materials and practical applications in quantum and electronic devices.

\section{SUMMARY}

In this work, we demonstrated direct experimental observation of mode-dependent EPC matrix elements in WTe$_2$. Our measurements reveal that the temperature dependence of the EPC matrix elements is strongly direction-dependent. Additionally, we observed complex temperature-dependent behavior in the EPC matrix elements: along the X-S path, the coupling is stronger at 17 K than at 297 K, while along the S-Y path it is enhanced at 297 K. Along X-$\Gamma$-Y the coupling strengths remain comparatively consistent between the two temperatures, with the exception of LM1 along $\Gamma$-X. We attribute this behavior to the temperature-induced Lifshitz transition at \textasciitilde{}160K, where the shift in chemical potential dramatically alters the Fermi surface topology and consequently modifies the Lindhard response function, which in turn gives rise to temperature-dependent EPC matrix elements. The significance of EPC is further evidenced by our thermal conductivity analysis - while DFT calculations considering only phonon-phonon scattering match experimental data well at room temperature (where phonon-phonon scattering dominates), they significantly overestimate thermal conductivity at low temperatures where EPC becomes the primary scattering mechanism. These findings establish mode- and direction-resolved EPC measurements as a sensitive probe of Fermi-surface topology and its temperature evolution in topological semimetals. Our work substantially enhances the comprehensive framework for understanding the intricate interplay between electronic structure, phonon dynamics, and transport properties in WTe$_2$, providing critical insights that extend beyond this specific material to guide the strategic manipulation of EPC in diverse layered materials for next-generation quantum and electronic applications.

\section*{Acknowledgment}
This work is supported by the Department of the Navy, Office of Naval Research, grant number N00014-22-1-2357. We thank Prof. Da-Wei Shen from the Chinese Academy of Sciences, Prof. D. D. Sarma from the Indian Institute of Science, and Prof. Adam Kaminski from Iowa State University for sharing their published ARPES data with us for comparison. We thank the National Science Foundation under 1726077 for single-crystal diffraction experiments.

\bibliography{refs}

@article{ref1,
  author  = {Da Cunha, W. F. and Neto, P. H. D. O. and Ribeiro Junior, L. A. and Silva, G. M. E.},
  title   = {Quasiparticle description of transition metal dichalcogenide nanoribbons},
  journal = {Phys. Rev. B},
  volume  = {99},
  pages   = {035405},
  year    = {2019},
  doi     = {10.1103/PhysRevB.99.035405}
}

@article{ref2,
  author  = {Glazov, M. M. and Semina, M. A. and Robert, C. and Urbaszek, B. and Amand, T. and Marie, X.},
  title   = {Intervalley polaron in atomically thin transition metal dichalcogenides},
  journal = {Phys. Rev. B},
  volume  = {100},
  pages   = {041301(R)},
  year    = {2019},
  doi     = {10.1103/PhysRevB.100.041301}
}

@article{ref3,
  author  = {Nie, Z. and others},
  title   = {Tailoring exciton dynamics of monolayer transition metal dichalcogenides by interfacial electron-phonon coupling},
  journal = {Commun. Phys.},
  volume  = {2},
  pages   = {103},
  year    = {2019},
  doi     = {10.1038/s42005-019-0202-0}
}

@article{ref4,
  author  = {Wijayaratne, K. and Zhao, J. and Malliakas, C. and Chung, D. Young and Kanatzidis, M. G. and Chatterjee, U.},
  title   = {Spectroscopic signature of moment-dependent electron-phonon coupling in {2H-TaS$_2$}},
  journal = {J. Mater. Chem. C},
  volume  = {5},
  pages   = {11310},
  year    = {2017},
  doi     = {10.1039/C7TC02641B}
}

@misc{Huang2026CDW,
  author        = {Huang, Han and others},
  title         = {Anomalous Thermal Conductivity Reversal Driven by a Fluctuating Charge Density Wave},
  year          = {2026},
  eprint        = {2603.15915},
  archivePrefix = {arXiv},
  primaryClass  = {cond-mat.str-el}
}

@article{ref5,
  author  = {Jadczak, J. and Kutrowska-Girzycka, J. and Schindler, J. J. and Debus, J. and Watanabe, K. and Taniguchi, T. and Ho, C. and Bryja, L.},
  title   = {Investigations of Electron-Electron and Interlayer Electron-Phonon Coupling in van der {Waals} {hBN/WSe$_2$/hBN} Heterostructures by Photoluminescence Excitation Experiments},
  journal = {Materials},
  volume  = {14},
  pages   = {399},
  year    = {2021},
  doi     = {10.3390/ma14020399}
}

@article{ref6,
  author  = {Lu, P. and others},
  title   = {Origin of superconductivity in the {Weyl} semimetal {WTe$_2$} under pressure},
  journal = {Phys. Rev. B},
  volume  = {94},
  pages   = {224512},
  year    = {2016},
  doi     = {10.1103/PhysRevB.94.224512}
}

@article{ref7,
  author  = {Anemone, G. and others},
  title   = {Electron--phonon coupling in superconducting {1T-PdTe$_2$}},
  journal = {npj 2D Mater. Appl.},
  volume  = {5},
  pages   = {25},
  year    = {2021},
  doi     = {10.1038/s41699-021-00204-5}
}

@article{ref8,
  author  = {Sohier, T. and Ponomarev, E. and Gibertini, M. and Berger, H. and Marzari, N. and Ubrig, N. and Morpurgo, A. F.},
  title   = {Enhanced Electron-Phonon Interaction in Multivalley Materials},
  journal = {Phys. Rev. X},
  volume  = {9},
  pages   = {031019},
  year    = {2019},
  doi     = {10.1103/PhysRevX.9.031019}
}

@article{ref9,
  author  = {Ali, M. N. and others},
  title   = {Large, non-saturating magnetoresistance in {WTe$_2$}},
  journal = {Nature},
  volume  = {514},
  pages   = {205},
  year    = {2014},
  doi     = {10.1038/nature13763}
}

@article{ref10,
  author  = {Zhou, Y. and others},
  title   = {Pressure-induced {Td} to {1T$'$} structural phase transition in {WTe$_2$}},
  journal = {AIP Adv.},
  volume  = {6},
  pages   = {075008},
  year    = {2016},
  doi     = {10.1063/1.4959026}
}

@article{ref11,
  author  = {Du, L. and Molas, M. R. and Huang, Z. and Zhang, G. and Wang, F. and Sun, Z.},
  title   = {Moir\'e photonics and optoelectronics},
  journal = {Science},
  volume  = {379},
  pages   = {eadg0014},
  year    = {2023},
  doi     = {10.1126/science.adg0014}
}

@article{ref12,
  author  = {Tang, H. and Shi, W. and Ding, Y. and Qi, J. and Wu, S. and Liu, W. and Wang, G. and Fan, J. and Zhang, R. and Zhang, G.},
  title   = {Effects of self-limiting oxide layer on optical and electronic properties of {WTe$_2$} for optoelectronic applications},
  journal = {Appl. Surf. Sci.},
  volume  = {684},
  pages   = {161913},
  year    = {2025},
  doi     = {10.1016/j.apsusc.2024.161913}
}

@article{ref13,
  author  = {Hsu, Y.-T. and Cole, W. S. and Zhang, R.-X. and Sau, J. D.},
  title   = {Inversion-protected Higher-order Topological Superconductivity in Monolayer {WTe$_2$}},
  journal = {Phys. Rev. Lett.},
  volume  = {125},
  pages   = {097001},
  year    = {2020},
  doi     = {10.1103/PhysRevLett.125.097001}
}

@article{ref14,
  author  = {Jahin, A. and Wang, Y.},
  title   = {Higher-order topological superconductivity in monolayer {WTe$_2$} from repulsive interactions},
  journal = {Phys. Rev. B},
  volume  = {108},
  pages   = {014509},
  year    = {2023},
  doi     = {10.1103/PhysRevB.108.014509}
}

@article{ref15,
  author  = {Marques, M. A. L. and L{\"u}ders, M. and Lathiotakis, N. N. and Profeta, G. and Floris, A. and Fast, L. and Continenza, A. and Gross, E. K. U. and Massidda, S.},
  title   = {Ab initio theory of superconductivity. {II}. {Application} to elemental metals},
  journal = {Phys. Rev. B},
  volume  = {72},
  pages   = {024546},
  year    = {2005},
  doi     = {10.1103/PhysRevB.72.024546}
}

@article{ref16,
  author  = {Leonardo, A. and Sklyadneva, I. Y. and Silkin, V. M. and Echenique, P. M. and Chulkov, E. V.},
  title   = {Ab initio calculation of the phonon-induced contribution to the electron-state linewidth on the {Mg(0001)} surface versus bulk {Mg}},
  journal = {Phys. Rev. B},
  volume  = {76},
  pages   = {035404},
  year    = {2007},
  doi     = {10.1103/PhysRevB.76.035404}
}

@article{ref17,
  author  = {Liao, B. and Qiu, B. and Zhou, J. and Huberman, S. and Esfarjani, K. and Chen, G.},
  title   = {Significant reduction of lattice thermal conductivity by the electron-phonon interaction in silicon with high carrier concentrations: A first-principles study},
  journal = {Phys. Rev. Lett.},
  volume  = {114},
  pages   = {115901},
  year    = {2015},
  doi     = {10.1103/PhysRevLett.114.115901}
}

@article{ref18,
  author  = {Wu, Y. and Jo, N. H. and Ochi, M. and Huang, L. and Mou, D. and Bud'ko, S. L. and Canfield, P. C. and Trivedi, N. and Arita, R. and Kaminski, A.},
  title   = {Temperature-Induced {Lifshitz} Transition in {WTe$_2$}},
  journal = {Phys. Rev. Lett.},
  volume  = {115},
  pages   = {166602},
  year    = {2015},
  doi     = {10.1103/PhysRevLett.115.166602}
}

@article{ref19,
  author  = {Devereaux, T. P. and Cuk, T. and Shen, Z.-X. and Nagaosa, N.},
  title   = {Anisotropic Electron-Phonon Interaction in the Cuprates},
  journal = {Phys. Rev. Lett.},
  volume  = {93},
  pages   = {117004},
  year    = {2004},
  doi     = {10.1103/PhysRevLett.93.117004}
}

@article{ref20,
  author  = {Lanzara, A. and others},
  title   = {Evidence for ubiquitous strong electron--phonon coupling in high-temperature superconductors},
  journal = {Nature},
  volume  = {412},
  pages   = {510},
  year    = {2001},
  doi     = {10.1038/35087518}
}

@article{ref21,
  author  = {Pintschovius, L.},
  title   = {Electron--phonon coupling effects explored by inelastic neutron scattering},
  journal = {Phys. Status Solidi B},
  volume  = {242},
  pages   = {30},
  year    = {2005},
  doi     = {10.1002/pssb.200404951}
}

@article{ref22,
  author  = {Qin, H. and Shi, J. and Cao, Y. and Wu, K. and Zhang, J. and Plummer, E. W. and Wen, J. and Xu, Z. J. and Gu, G. D. and Guo, J.},
  title   = {Direct determination of the electron-phonon coupling matrix element in a correlated system},
  journal = {Phys. Rev. Lett.},
  volume  = {105},
  pages   = {256402},
  year    = {2010},
  doi     = {10.1103/PhysRevLett.105.256402}
}

@article{ref23,
  author  = {Dashwood, C. D. and others},
  title   = {Probing Electron-Phonon Interactions Away from the {Fermi} Level with Resonant Inelastic X-Ray Scattering},
  journal = {Phys. Rev. X},
  volume  = {11},
  pages   = {041052},
  year    = {2021},
  doi     = {10.1103/PhysRevX.11.041052}
}

@article{ref24,
  author  = {Chia, E. E. M. and others},
  title   = {Doping dependence of the electron--phonon and electron--spin fluctuation interactions in the high-{$T_c$} superconductor {Bi$_2$Sr$_2$CaCu$_2$O$_{8+\delta}$}},
  journal = {New J. Phys.},
  volume  = {15},
  pages   = {103027},
  year    = {2013},
  doi     = {10.1088/1367-2630/15/10/103027}
}

@article{ref25,
  author  = {Kielar, S. and Li, C. and Huang, H. and Hu, R. and Slebodnick, C. and Alatas, A. and Tian, Z.},
  title   = {Anomalous lattice thermal conductivity increase with temperature in cubic {GeTe} correlated with strengthening of second-nearest neighbor bonds},
  journal = {Nat. Commun.},
  volume  = {15},
  pages   = {6981},
  year    = {2024},
  doi     = {10.1038/s41467-024-51377-8}
}

@article{ref26,
  author  = {Ma, H. and Ma, Y. and Wang, H. and Slebodnick, C. and Alatas, A. and Urban, J. J. and Tian, Z.},
  title   = {Experimental Phonon Dispersion and Lifetimes of Tetragonal {CH$_3$NH$_3$PbI$_3$} Perovskite Crystals},
  journal = {J. Phys. Chem. Lett.},
  volume  = {10},
  pages   = {1},
  year    = {2019},
  doi     = {10.1021/acs.jpclett.8b03419}
}

@article{ref27,
  author  = {Ma, H. and Li, C. and Tang, S. and Yan, J. and Alatas, A. and Lindsay, L. and Sales, B. C. and Tian, Z.},
  title   = {Boron arsenide phonon dispersion from inelastic x-ray scattering: Potential for ultrahigh thermal conductivity},
  journal = {Phys. Rev. B},
  volume  = {94},
  pages   = {220303(R)},
  year    = {2016},
  doi     = {10.1103/PhysRevB.94.220303}
}

@article{ref28,
  author  = {Tian, Z. T. and Li, M. D. and Ren, Z. S. and Ma, H. and Alatas, A. and Wilson, S. D. and Li, J.},
  title   = {Inelastic x-ray scattering measurements of phonon dispersion and lifetimes in {PbTe$_{1-x}$Se$_x$} alloys},
  journal = {J. Phys.: Condens. Matter},
  volume  = {27},
  pages   = {375403},
  year    = {2015},
  doi     = {10.1088/0953-8984/27/37/375403}
}

@article{ref29,
  author  = {Lee, C. H. and Silva, E. C. and Calderin, L. and Nguyen, M. A. T. and Hollander, M. J. and Bersch, B. and Mallouk, T. E. and Robinson, J. A.},
  title   = {Tungsten Ditelluride: A layered semimetal},
  journal = {Sci. Rep.},
  volume  = {5},
  pages   = {10013},
  year    = {2015},
  doi     = {10.1038/srep10013}
}

@article{ref30,
  author  = {Kang, D. and others},
  title   = {Superconductivity emerging from a suppressed large magnetoresistant state in tungsten ditelluride},
  journal = {Nat. Commun.},
  volume  = {6},
  pages   = {7804},
  year    = {2015},
  doi     = {10.1038/ncomms8804}
}

@article{ref31,
  author  = {Pan, X.-C. and Chen, X. and Liu, H. and Feng, Y. and Wei, Z. and Zhou, Y. and Chi, Z. and Pi, L. and Yen, F. and Song, F.},
  title   = {Pressure-driven dome-shaped superconductivity and electronic structural evolution in tungsten ditelluride},
  journal = {Nat. Commun.},
  volume  = {6},
  pages   = {7805},
  year    = {2015},
  doi     = {10.1038/ncomms8805}
}

@article{ref32,
  author  = {Tiwari, A. and others},
  title   = {Giant c-axis nonlinear anomalous {Hall} effect in {T$_d$-MoTe$_2$} and {WTe$_2$}},
  journal = {Nat. Commun.},
  volume  = {12},
  pages   = {2049},
  year    = {2021},
  doi     = {10.1038/s41467-021-22343-5}
}

@article{ref33,
  author  = {Vool, U. and others},
  title   = {Imaging phonon-mediated hydrodynamic flow in {WTe$_2$}},
  journal = {Nat. Phys.},
  volume  = {17},
  pages   = {1216},
  year    = {2021},
  doi     = {10.1038/s41567-021-01341-w}
}

@article{ref34,
  author  = {Xie, W. and Yang, F. and Xu, L. and Li, X. and Zhu, Z. and Behnia, K.},
  title   = {Purity-dependent {Lorenz} number, electron hydrodynamics and electron-phonon coupling in {WTe$_2$}},
  journal = {Sci. China Phys. Mech. Astron.},
  volume  = {67},
  pages   = {287014},
  year    = {2024},
  doi     = {10.1007/s11433-024-2404-0}
}

@article{ref35,
  author  = {Sakano, M. and others},
  title   = {Odd-even layer-number effect of valence-band spin splitting in {WTe$_2$}},
  journal = {Phys. Rev. Res.},
  volume  = {4},
  pages   = {023247},
  year    = {2022},
  doi     = {10.1103/PhysRevResearch.4.023247}
}

@article{ref36,
  author  = {Wu, C. and Liu, C. and Tao, Y. and Zhang, Y. and Chen, Y.},
  title   = {Anomalous layer thickness dependent thermal conductivity of {T$_d$-WTe$_2$} through first-principles calculation},
  journal = {Phys. Lett. A},
  volume  = {384},
  pages   = {126751},
  year    = {2020},
  doi     = {10.1016/j.physleta.2020.126751}
}

@article{ref37,
  author  = {Wang, Y. L. and others},
  title   = {Origin of the turn-on temperature behavior in {WTe$_2$}},
  journal = {Phys. Rev. B},
  volume  = {92},
  pages   = {180402(R)},
  year    = {2015},
  doi     = {10.1103/PhysRevB.92.180402}
}

@article{ref38,
  author  = {Jing, R. and others},
  title   = {Terahertz response of monolayer and few-layer {WTe$_2$} at the nanoscale},
  journal = {Nat. Commun.},
  volume  = {12},
  pages   = {5594},
  year    = {2021},
  doi     = {10.1038/s41467-021-23933-z}
}

@article{ref39,
  author  = {Lin, E. C. and Lin, Y. T. and Chou, C. T. and Chen, C. A. and Wu, Y. J. and Chen, P. H. and Lee, S. F. and Chang, C. S. and Chen, Y. F. and Lee, Y. H.},
  title   = {Enhanced Magnetoresistance of Doped {WTe$_2$} Single Crystals},
  journal = {ACS Appl. Electron. Mater.},
  volume  = {4},
  pages   = {4540},
  year    = {2022},
  doi     = {10.1021/acsaelm.2c00763}
}

@article{ref40,
  author  = {Krottenm{\"u}ller, M. and Ebad-Allah, J. and S{\"u}ss, V. and Felser, C. and Kuntscher, C. A.},
  title   = {Optical conductivity of the type-{II} {Weyl} semimetal {WTe$_2$} under pressure},
  journal = {Phys. Rev. B},
  volume  = {102},
  pages   = {075122},
  year    = {2020},
  doi     = {10.1103/PhysRevB.102.075122}
}

@article{ref41,
  author  = {Ma, H. and others},
  title   = {Supercompliant and Soft {(CH$_3$NH$_3$)$_3$Bi$_2$I$_9$} Crystal with Ultralow Thermal Conductivity},
  journal = {Phys. Rev. Lett.},
  volume  = {123},
  pages   = {155901},
  year    = {2019},
  doi     = {10.1103/PhysRevLett.123.155901}
}

@article{ref42,
  author  = {Ma, H. and Ma, Y. and Wang, H. and Slebodnick, C. and Alatas, A. and Urban, J. J. and Tian, Z.},
  title   = {Experimental Phonon Dispersion and Lifetimes of Tetragonal {CH$_3$NH$_3$PbI$_3$} Perovskite Crystals},
  journal = {J. Phys. Chem. Lett.},
  volume  = {10},
  pages   = {1},
  year    = {2019},
  doi     = {10.1021/acs.jpclett.8b03419}
}

@article{ref43,
  author  = {Ma, H. and Li, C. and Tang, S. and Yan, J. and Alatas, A. and Lindsay, L. and Sales, B. C. and Tian, Z.},
  title   = {Boron arsenide phonon dispersion from inelastic x-ray scattering: Potential for ultrahigh thermal conductivity},
  journal = {Phys. Rev. B},
  volume  = {94},
  pages   = {220303(R)},
  year    = {2016},
  doi     = {10.1103/PhysRevB.94.220303}
}

@article{ref44,
  author  = {Tian, Z. and Li, M. and Ren, Z. and Ma, H. and Alatas, A. and Wilson, S. D. and Li, J.},
  title   = {Inelastic x-ray scattering measurements of phonon dispersion and lifetimes in {PbTe$_{1-x}$Se$_x$} alloys},
  journal = {J. Phys.: Condens. Matter},
  volume  = {27},
  pages   = {375403},
  year    = {2015},
  doi     = {10.1088/0953-8984/27/37/375403}
}

@article{ref45,
  author  = {Li, C. and Ma, H. and Tian, Z.},
  title   = {Thermoelectric properties of crystalline and amorphous polypyrrole: A computational study},
  journal = {Appl. Therm. Eng.},
  volume  = {111},
  pages   = {1441},
  year    = {2017},
  doi     = {10.1016/j.applthermaleng.2016.08.154}
}

@article{ref46,
  author  = {Dai, J. and Tian, Z.},
  title   = {Large thermal conductivity of boron suboxides despite complex structures},
  journal = {Appl. Phys. Lett.},
  volume  = {118},
  pages   = {041901},
  year    = {2021},
  doi     = {10.1063/5.0034906}
}

@article{ref47,
  author  = {Tian, Z. and Garg, J. and Esfarjani, K. and Shiga, T. and Shiomi, J. and Chen, G.},
  title   = {Phonon conduction in {PbSe}, {PbTe}, and {PbTe$_{1-x}$Se$_x$} from first-principles calculations},
  journal = {Phys. Rev. B},
  volume  = {85},
  pages   = {184303},
  year    = {2012},
  doi     = {10.1103/PhysRevB.85.184303}
}

@article{ref48,
  author  = {Blaha, P. and Schwarz, K. and Tran, F. and Laskowski, R. and Madsen, G. K. H. and Marks, L. D.},
  title   = {{WIEN2k}: An {APW+lo} program for calculating the properties of solids},
  journal = {J. Chem. Phys.},
  volume  = {152},
  pages   = {074101},
  year    = {2020},
  doi     = {10.1063/1.5143061}
}

@article{ref49,
  author  = {Liu, G. and Liu, H. and Zhou, J. and Wan, X.},
  title   = {Temperature effect on lattice and electronic structures of {WTe$_2$} from first-principles study},
  journal = {J. Appl. Phys.},
  volume  = {121},
  pages   = {045104},
  year    = {2017},
  doi     = {10.1063/1.4974946}
}

@article{ref50,
  author  = {Li, W. and Carrete, J. and Katcho, N. A. and Mingo, N.},
  title   = {{ShengBTE}: A solver of the {Boltzmann} transport equation for phonons},
  journal = {Comput. Phys. Commun.},
  volume  = {185},
  pages   = {1747},
  year    = {2014},
  doi     = {10.1016/j.cpc.2014.02.015}
}

@article{ref51,
  author  = {Jana, M. K. and Singh, A. and Late, D. J. and Rajamathi, C. R. and Biswas, K. and Felser, C. and Waghmare, U. V. and Rao, C. N. R.},
  title   = {A combined experimental and theoretical study of the structural, electronic and vibrational properties of bulk and few-layer {Td-WTe$_2$}},
  journal = {J. Phys.: Condens. Matter},
  volume  = {27},
  pages   = {285401},
  year    = {2015},
  doi     = {10.1088/0953-8984/27/28/285401}
}

@article{ref52,
  author  = {Qian, X. and Jiang, P. and Yu, P. and Gu, X. and Liu, Z. and Yang, R.},
  title   = {Anisotropic thermal transport in van der {Waals} layered alloys {WSe$_{2(1-x)}$Te$_{2x}$}},
  journal = {Appl. Phys. Lett.},
  volume  = {112},
  pages   = {241901},
  year    = {2018},
  doi     = {10.1063/1.5028258}
}

@article{ref53,
  author  = {Liu, G. and Sun, H. Y. and Zhou, J. and Li, Q. F. and Wan, X. G.},
  title   = {First-principles study of lattice thermal conductivity of {Td-WTe$_2$}},
  journal = {New J. Phys.},
  volume  = {18},
  pages   = {033017},
  year    = {2016},
  doi     = {10.1088/1367-2630/18/3/033017}
}

@article{ref54,
  author  = {Lindroth, D. O. and Erhart, P.},
  title   = {Thermal transport in van der {Waals} solids from first-principles calculations},
  journal = {Phys. Rev. B},
  volume  = {94},
  pages   = {115205},
  year    = {2016},
  doi     = {10.1103/PhysRevB.94.115205}
}

\end{document}